\documentclass[11pt,a4paper]{article}
\usepackage[T1]{fontenc}
\usepackage[utf8]{inputenc}
\usepackage{lmodern,amsmath,amssymb,graphicx,booktabs,tabularx,array,listings,xcolor}
\usepackage[a4paper,margin=25mm]{geometry}
\definecolor{articleblue}{RGB}{0,0,140}
\usepackage[unicode,colorlinks=true,linkcolor={articleblue},citecolor={articleblue},urlcolor=black]{hyperref}
\usepackage{microtype}
\title{\LARGE\bfseries An Interdisciplinary Teaching Design for Quantum Tunneling from One-Dimensional to Multidimensional Systems}
\author{Truong Tuan Vu, Pham Thi Bich Thao, Vo Khuong Dien, and Nguyen Thanh Tien\\[4.7pt]
\small College of Natural Science, Can Tho University,\\
\small 3-2 Road, Can Tho City 94000, Vietnam\\[3.5pt]
\small Corresponding author: Nguyen Thanh Tien (\href{mailto:nttien@ctu.edu.vn}{\texttt{nttien@ctu.edu.vn}})}
\date{2 December 2026\quad\hspace{4pt}}
\begin{document}
\maketitle
\begin{abstract}

This article presents a profession-oriented, interdisciplinary lesson-design study for integrated education in university quantum mechanics. The proposed sequence retains the analytical solution of the one-dimensional rectangular barrier and explicitly connects quantum physics, mathematical modeling, Python-based numerical simulation, quantum-circuit representations, and selected semiconductor and quantum-technology contexts. Instructor-prepared Qiskit and PennyLane examples support a progression from wave-packet transmission in one dimension to oblique incidence in two dimensions and a separable three-dimensional case. The Hamiltonian-to-circuit mapping uses finite grids, diagonal phase operators, quantum Fourier transforms, and symmetric split-operator evolution. Reproducible computational examples and suggested student outputs illustrate the intended conceptual connections and the limits of transferring idealized tunneling models to professional applications. The proposed lesson design has not yet undergone pedagogical classroom experimentation. Its feasibility, instructional duration, and effects on student learning remain to be investigated in future empirical studies.

\end{abstract}


\section{Introduction}

The rectangular potential barrier is among the standard examples in an undergraduate quantum-mechanics course. Students solve the time-independent Schrödinger equation on successive intervals, impose continuity at the interfaces, and derive the reflection and transmission coefficients. This derivation is indispensable, but an exclusive emphasis on matching algebra can leave little opportunity to study finite wave packets, incidence angles, or obstacles whose shape varies in more than one coordinate. We do not assume this time constraint is universal; it motivates an optional extension for courses with limited contact hours.

Research in physics education has documented difficulties with the meaning of the wave function, energy, and bound versus scattering states \cite{ref1,ref2,ref3}. An especially important distinction is that a stationary transmission coefficient at a single energy is not generally identical to the transmission probability of a finite wave packet \cite{ref4}. A teaching approach that connects equations to representations and observables may help instructors address these difficulties, although any improvement in learning requires an empirical study before it can be claimed.

Interdisciplinary teaching in higher education is not equivalent to placing examples from several fields side by side. It requires learners to connect and evaluate disciplinary concepts and methods in a shared problem context, while preserving each discipline’s explanatory boundaries \cite{ref5,ref6}. Here \emph{integrated education} denotes a deliberately designed connection among quantum mechanics, mathematical representations, computational modeling, quantum-circuit concepts, and domain-specific interpretation. Integrated-STEM frameworks emphasize authentic contexts and explicit conceptual links across fields \cite{ref7,ref8}; these frameworks inform the design but do not by themselves establish learning benefits in a university quantum-mechanics course.

Quantum circuits are not new tools for Schrödinger dynamics. Early work constructed circuits for one-dimensional Schrödinger equations \cite{ref9}; later studies treated tunneling amplitudes in digital simulation \cite{ref10}, explored one- and two-dimensional quantum walks with potential barriers \cite{ref11}, and studied quantum tunneling with noise mitigation \cite{ref12}. Related pedagogical expositions have also used Green’s functions as an alternative mathematical entry point to quantum-mechanics problems \cite{ref13,ref14}. On the pedagogical side, a Bloch-sphere/Quantum Composer treatment has been developed for a two-level approximation to a double-well tunneling system \cite{ref15}. Multidimensional quantum-confinement Hamiltonians have also been encoded with variational quantum circuits \cite{ref16}. These contributions preclude any claim that the circuit machinery or multidimensional quantum simulation is introduced here for the first time.

Our more modest purpose is to develop a \emph{profession-oriented, interdisciplinary lesson design with explicit disciplinary connections and checkable student outputs}: (i) retain the exact stationary 1D answer, (ii) show how a wave-packet propagation circuit encodes the same Hamiltonian, (iii) use tensor-product position registers to investigate a 2D barrier at oblique incidence, (iv) explain a separable 3D case, and (v) contrast the planar barrier with an obstacle that can also be bypassed. The educational contribution is the alignment of physical concepts, mathematical and computational tools, circuit representations, and discipline-specific transfer questions into a proposed integrated-education sequence, supported by computations that are open to verification. We do not claim a new quantum algorithm, hardware demonstration, or measured improvement in student understanding.

\section{Profession-oriented interdisciplinary lesson design and implementation conditions}

\subsection{Tunneling as a shared concept across professional pathways}

Quantum tunneling is not confined to an advanced quantum-mechanics syllabus. Band-to-band tunneling is a switching mechanism of tunnel field-effect transistors, which are studied as alternatives for low-power electronic devices \cite{ref17}. Gate-controlled tunneling and exchange coupling are relevant to coupled semiconductor quantum dots and quantum-dot spin qubits \cite{ref18}. Josephson junctions, which involve coherent tunneling of Cooper pairs, are central components of superconducting quantum circuits \cite{ref19}. The same \emph{word} “tunneling” thus spans several physical models; a rectangular single-particle barrier is an introduction to evanescent amplitudes, probability current, and geometry, not an adequate device-level model of any of these technologies.

The pedagogical importance of confinement geometry is also reflected in semiconductor research. For example, calculations of width-dependent hole mobility in narrow square Si/SiGe/Si quantum wells emphasize the role of well dimensions and interface-related scattering \cite{ref20}. Studies of AlN/AlGaN/AlN semiparabolic wells combine finite-barrier Poisson–Schrödinger modeling with intersubband optical absorption \cite{ref21}; simulations of semiconductor quantum dots with box-, dome-, and pyramid-like confinement show how geometry changes electronic states and optical spectra \cite{ref22}. In a neighboring low-dimensional transport setting, first-principles and nonequilibrium Green-function calculations for strained monolayer GeS illustrate how material-specific quantum transport extends beyond idealized textbook barriers \cite{ref23}. Related DFT–NEGF studies of strained penta-SiC$_2$ nanoribbons \cite{ref24} and pentagonal PdSe$_2$ nanoribbons \cite{ref25} further illustrate why geometry, microscopic electronic structure, and external perturbations matter when interpreting nanoscale electronic transport. These examples are not calculations of the rectangular-barrier tunneling problems taught here. They motivate recognition of the limitations of one-dimensional potential profiles, but none investigates quantum-circuit-based tunneling instruction or establishes a teaching-time reduction.

\begin{table}[t]
\centering
\caption{Profession-related contexts are prompts for interdisciplinary transfer, not evidence of device-level predictive simulation or career outcomes. The rectangular barrier is an explicitly idealized pedagogical bridge.}\label{tab:1}
\small
\begin{tabular}{@{}p{0.19\linewidth}p{0.34\linewidth}p{0.37\linewidth}@{}}\toprule
Learner pathway & Physical motivation & Appropriate transfer question / limitation\\\midrule
Semiconductor-device engineering & Band-to-band tunneling in tunnel FETs \cite{ref17} & How do barrier width and normal energy alter transmission? Realistic devices also require bands, effective masses, electrostatics and transport.\\[3pt]
Semiconductor quantum hardware & Tunable interdot coupling and exchange \cite{ref18} & Which parts of a double-well picture resemble interdot transfer? Spin, interactions and many-body effects are outside this single-particle model.\\[3pt]
Superconducting quantum computing & Josephson-junction tunneling \cite{ref19} & Which ideas about coherent phase and barriers transfer? The physical degrees of freedom and Hamiltonian are different.\\[3pt]
Computational quantum mechanics & Hamiltonian discretization and simulation \cite{ref26,ref27} & How are a continuum operator, unitary matrix, circuit and sampled observable related? A classical FFT emulator does not imply hardware speedup.\\[3pt]
\bottomrule
\end{tabular}
\end{table}

For students in electrical engineering, semiconductor devices, computer engineering, and quantum information, a useful curricular objective is to \emph{interpret} tunneling and the assumptions of a model even when there is no time for detailed analytic treatment of every nonseparable barrier. This is a proposed resource-allocation rationale, \emph{not} a measured claim that all interdisciplinary curricula are short or that circuits teach tunneling faster. The lesson is designed to reallocate attention from repeating boundary-matching exercises toward interpreting models and verifying computational representations. Whether it ultimately reduces total instructional time is an empirical question, because Python preparation, circuit vocabulary, simulation setup, and model verification also require effort.

\subsection{The integrated-education design rationale}

The present study is a \emph{lesson-design proposal for profession-oriented, interdisciplinary higher education}, not an evaluation of an instructional intervention. The organizing problem is common to several fields: how does a model of quantum transmission change when representation, dimensionality, and physical context change? The teaching sequence makes five connections explicit. \emph{Quantum physics} supplies the Schrödinger equation, probability current, and tunneling interpretation. \emph{Mathematics} supplies matching conditions, Fourier transforms, tensor products, and separability. \emph{Computational science} supplies discretization, numerical propagation, and convergence checks. \emph{Quantum information} supplies register encoding and the circuit meaning of potential and kinetic phase operators. \emph{Professional context} supplies questions from semiconductor devices, nanoelectronics, and quantum hardware, together with a required statement of where the ideal single-particle model ceases to be adequate.

The design follows three principles drawn, with appropriate caution, from integrated-education research: (i) connections between disciplines must be specified rather than inferred from a common theme \cite{ref28,ref8}; (ii) inquiry and model-based tasks should have an observable reasoning product rather than requiring students merely to execute software \cite{ref29,ref7}; and (iii) intended outcomes, learning activities, and evidence of attainment should be aligned \cite{ref30,ref6}. The K–12 integrated-STEM literature informs these design principles but is not treated as evidence of effectiveness in higher education. Moreover, this is an integration of disciplinary \emph{knowledge and practices}, not a complete engineering-design project or professional certification exercise.

Integration is made assessable through a repeated \emph{representation}–\allowbreak \emph{prediction}–\allowbreak \emph{verification}–\allowbreak \emph{transfer} task. For example, in the 2D module a learner must relate the physical conservation of transverse momentum to the mathematical quantity $E_x=E\cos^2\theta$, check the change in a computed transmission observable, and identify a device assumption that the planar barrier omits. In the Hamiltonian-to-circuit module the learner must connect a potential term to its diagonal phase gate and justify the numerical result against a matrix or FFT reference. These are \emph{proposed student artifacts}, not observations from actual participants. Table~\ref{tab:4} and Sec.~\ref{sec:protocol} operationalize the connections without prescribing how many minutes they require.

\subsection{Entry requirements: Python is necessary for the hands-on version}\label{sec:python}

The target students are expected to have taken introductory quantum mechanics through the 1D stationary barrier, basic linear algebra (matrix multiplication, eigenvectors, tensor products), complex numbers, and a \emph{working knowledge of Python}. Before class, students complete a short diagnostic: (P1) create a NumPy array and apply an elementwise complex exponential; (P2) normalize a sampled wave function using \texttt{np.sum(np.abs(psi)**2)}; (P3) reshape and plot a 2D probability array; and (P4) change a parameter and explain the resulting graph. Students who need a Python refresher are offered an optional preparatory notebook before the lesson. Its required study time, together with in-class and independent work, should be recorded rather than presumed in future pedagogical experiments.

Prior expertise in Qiskit or quantum-algorithm design is \emph{not} assumed. In the core path, the instructor supplies and checks the propagation circuit blocks and the Python notebook; students adjust only documented physical parameters. A short introduction to $|0\rangle$, $|1\rangle$, tensor products, phase gates, and the function of the QFT block is sufficient for conceptual interpretation. Learners without Python proficiency should receive a separate scaffold or a non-programming visualization; the present resource has not been tested for that population. IBM’s quantum-mechanics classroom resources likewise list familiarity with Python and elementary linear algebra as recommended background \cite{ref31}. As a separate example of locally developed scientific-computing practice, a Can Tho University-affiliated materials-science study implemented a Python/Google Colab workflow for machine-learned interatomic potentials \cite{ref32}. That study did not assess quantum-mechanics teaching outcomes and is cited here only as a Python-based computational case study, not as evidence that quantum circuits reduce instructional time.

\subsection{A proposed “predict–modify–run–explain” sequence}

\begin{figure}[t]
\centering
\includegraphics[width=1\linewidth]{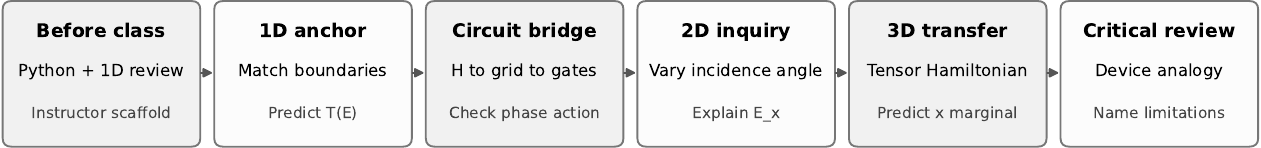}
\caption{Instructional workflow for students with basic Python knowledge. The instructor prepares and validates the quantum-circuit representation; students make physical predictions, change a small number of model parameters, compare with an analytic or numerical reference, and explain the observables and modeling assumptions.}\label{fig:1}
\end{figure}

The sequence is designed around constructive alignment: each conceptual connection is paired with a learner action and a checkable artifact \cite{ref30}. It also follows discipline-specific quantum-education curriculum guidance \cite{ref33}. In an adjacent, non-quantum instructional setting, instructor-oriented Raspberry Pi 5 models have been proposed for hands-on STEM/IoT activities \cite{ref34}. That work provides an example of computer-supported activity design, not evidence about teaching tunneling, Qiskit proficiency, or learning-time savings. Simulations should supplement, not replace, physical reasoning and guided questions \cite{ref35,ref36}. Figure~\ref{fig:1} specifies the proposed division of instructor and student activity; the integration is visible in the explicit transition from physical prediction to mathematical/circuit representation, computational verification, and professional transfer. Table~\ref{tab:4} outlines the sequence of teaching and learning activities without assigning durations; implementation time and learning outcomes will be evaluated in subsequent classroom research.

\noindent\textbf{Minimum learning outcomes.} After the sequence, learners should be able to: (O1) distinguish stationary $T(E)$ from finite-time packet probability; (O2) map $\hat H=\hat p^2/(2m)+V(\hat x)$ to a finite-grid Hamiltonian and identify the roles of QFT and phase gates; (O3) predict the dependence on incidence angle for a planar barrier; (O4) explain when a 3D problem factorizes; and (O5) distinguish tunneling through a barrier from diffraction and propagation around a finite obstacle; and (O6) transfer a justified concept or model from quantum mechanics to a selected professional context while stating at least one nontransferable assumption. These are intended learning outcomes, not demonstrated attainments; they must be assessed in a classroom deployment.

\section{Relationship to earlier studies}

The methods and physical benchmarks in this paper are well established. Table~\ref{tab:2} distinguishes inherited results from the scope of the present teaching resource. In particular, a quantum walk on a lattice with a coin degree of freedom need not coincide, step by step, with the Fourier split-step approximation to a continuous Schrödinger Hamiltonian. The educational model used here is specifically the latter. In pedagogical terms, the contribution is a concrete alignment of disciplinary connections, task prompts, and proposed outputs in a university quantum-mechanics context, drawing on integrated-education and interdisciplinary-engineering frameworks \cite{ref6,ref8}. No new gate synthesis procedure, tunneling formula, or multidimensional quantum algorithm is proposed.

\begin{table}[t]
\centering
\caption{Scope of selected precedents. The final row describes the present proposed instructional organization, not a claim to be the first use of circuits in education.}\label{tab:2}
\small
\begin{tabular}{@{}p{0.23\linewidth}p{0.32\linewidth}p{0.38\linewidth}@{}}\toprule
Literature & Established element & Boundary relevant here\\\midrule
Nakao and Matsuyama \cite{ref9} & Circuits for 1D Schrödinger dynamics & Circuit methods are inherited\\[3pt]
Mussardo et al. \cite{ref10} & Tunneling reflection/transmission amplitudes & Not new scattering measurements\\[3pt]
Varsamis et al. \cite{ref11} & Potential-dependent 1D/2D quantum walks & A distinct lattice/coin representation\\[3pt]
Bley et al. \cite{ref15} & Educational double-well dynamics on Bloch sphere & Two-level double-well model\\[3pt]
Yang and Guo \cite{ref16} & Multidimensional variational confinement & Not a new multidimensional solver\\[3pt]
This work & Analytic 1D \ensuremath{\to} packet \ensuremath{\to} oblique 2D \ensuremath{\to} separable 3D & A reproducible \emph{proposed} teaching sequence with model-diagnostic prompts\\[3pt]
\bottomrule
\end{tabular}
\end{table}

\section{The analytic anchor: a one-dimensional barrier}

\subsection{Stationary transmission}

For a particle of mass $m$ and energy $E$ incident from the left, consider
\begin{equation}
\hat H=-\frac{\hbar^2}{2m}\frac{d^2}{dx^2}+V(x),\qquad V(x)=\begin{cases}V_0,&0\le x<a,\\0,&\text{otherwise},\end{cases}\label{eq:1}
\end{equation}
with $V_0>0$. In the tunneling regime $0<E<V_0$, the wavenumbers outside and the inverse decay length inside the barrier are
\begin{equation}
k=\frac{\sqrt{2mE}}{\hbar},\quad \kappa=\frac{\sqrt{2m(V_0-E)}}{\hbar}.\label{eq:2}
\end{equation}
Students begin with the stationary ansatz
\begin{equation}
\psi(x)=\begin{cases}e^{ikx}+re^{-ikx},&x<0,\\ Ae^{\kappa x}+Be^{-\kappa x},&0\le x<a,\\te^{ikx},&x\ge a.\end{cases}\label{eq:3}
\end{equation}
Matching $\psi$ and $\psi\prime$ at $x=0$ and $x=a$ eliminates $A$ and $B$. For equal exterior wave numbers, the outgoing-to-incident flux ratio equals $|t|^2$. The resulting familiar expression is
\begin{equation}
T_{\mathrm{pw}}(E)=\left[1+\frac{V_0^2\sinh^2(\kappa a)}{4E(V_0-E)}\right]^{-1},\quad R_{\mathrm{pw}}(E)=1-T_{\mathrm{pw}}(E).\label{eq:4}
\end{equation}
Here the incident and outgoing potential energies are equal; no additional velocity ratio appears in Eq.~\eqref{eq:4}. The boundary can equivalently be centered at $x=0$ without changing transmission. We use a centered barrier for simulations.

The continuation above the barrier replaces $\kappa$ by $iq$ with $q=\sqrt{2m(E-V_0)}/\hbar$, so that the hyperbolic sine becomes a sine. Students should predict the trend of $T_{\mathrm{pw}}$ as $V_0$, $a$, and $E$ vary before viewing a plot.

\subsection{A packet is not a plane wave}

We take a normalizable incoming state of the form
\begin{equation}
\psi(x,0)\propto\exp\left[-\frac{(x-x_0)^2}{4\sigma_x^2}+ik_0x\right],\qquad x_0<0,\label{eq:5}
\end{equation}
for which the position probability variance is $\sigma_x^2$. For a sufficiently localized interaction, an asymptotic packet with positive incident momenta and spectral probability $|A(k)|^2$ obeys
\begin{equation}
T_{\mathrm{packet}}=\int_0^\infty |A(k)|^2T_{\mathrm{pw}}\left(\frac{\hbar^2 k^2}{2m}\right)\,dk,\label{eq:6}
\end{equation}
with the spectral density normalized over incoming positive momenta. This is not in general $T_{\mathrm{pw}}(\hbar^2 k_0^2/2m)$ \cite{ref4}. The numerical experiments below use negligible negative-momentum weight. Their finite-time right-region probability is an operational approximation to the asymptotic value, not an exact scattering amplitude.

\section{From Schrödinger dynamics to a circuit block}

\subsection{Encoding position and dimension}

Represent coordinate $x_\alpha$ by a uniform periodic computational grid with $N_\alpha=2^{n_\alpha}$ points. For $d$ spatial coordinates, the discretized state is
\begin{equation}
|\Psi\rangle=\sum_{j_1,\ldots,j_d}\Psi_{j_1\cdots j_d}|j_1\rangle\otimes\cdots\otimes|j_d\rangle,\quad\sum_{j_1,\ldots,j_d}|\Psi_{j_1\cdots j_d}|^2=1.\label{eq:7}
\end{equation}
This discrete $\ell^2$ amplitude is related to a sampled continuum wave function by multiplication by the square root of the cell volume, followed by normalization. For a grid with $N_\alpha=2^{n_\alpha}$, the qubit count is $n_{\mathrm{tot}}=\sum_\alpha n_\alpha$. \emph{Spatial dimension is not the number of qubits}. For instance, a $256\times128$ grid is two-dimensional and requires $8+7=15$ position qubits.

Write the grid Hamiltonian in spectral (pseudospectral) form as
\begin{equation}
H_d=K_d+V_d,\qquad K_d=F^\dagger\operatorname{diag}\left(\frac{\hbar^2|\mathbf{k}|^2}{2m}\right)F,\qquad V_d=\operatorname{diag}[V(\mathbf{x}_j)],\label{eq:8}
\end{equation}
where $F=\bigotimes_\alpha F_\alpha$ is the forward discrete Fourier transform (negative exponent convention). $K_d$ corresponds to the periodic spectral discretization, not the finite-difference kinetic matrix of every other quantum simulation method. The physical barrier is localized far from the periodic boundaries, and evolution is stopped before significant wrap-around.

\subsection{A worked Hamiltonian-to-circuit map}

The bridge to a gate-model computation can be taught without treating the circuit as a black box. Starting from the continuum operator $\hat H=\hat p^2/(2m)+V(\hat x)$, the instructor performs the following \emph{explicitly ordered} operations.

\paragraph{Step 1: choose the grid and sampled state.} For one coordinate, choose a box of length $L$, $N=2^n$ sites, spacing $\Delta x=L/N$, and points $x_j=x_{\min}+j\Delta x\;(j=0,\ldots,N-1)$. The computational states $|j\rangle$ are \emph{grid labels}, not physical lattice sites. With a properly sampled continuum state, set $c_j\simeq\sqrt{\Delta x}\,\psi(x_j)$ and renormalize so that $\sum_j|c_j|^2=1$. A general loading operation $|0\rangle^{\otimes n}\mapsto\sum_j c_j|j\rangle$ has its own circuit cost; it is supplied or classically initialized in our demonstrations rather than assumed efficient.

\paragraph{Step 2: construct a finite-dimensional Hamiltonian.} The potential becomes $V_d=\sum_j V(x_j)|j\rangle\langle j|$, a real diagonal matrix. With the normalized \emph{forward} Fourier transform
\begin{equation}
F_-|j\rangle=\frac{1}{\sqrt N}\sum_{\ell=0}^{N-1}e^{-2\pi ij\ell/N}|\ell\rangle,\quad k_\ell=\frac{2\pi}{L}\begin{cases}\ell,&0\le\ell<N/2,\\\ell-N,&N/2\le\ell<N,\end{cases}\label{eq:9}
\end{equation}
we obtain
\begin{equation}
K_d=F_-^\dagger\operatorname{diag}\left(\frac{\hbar^2 k_\ell^2}{2m}\right)F_-,\qquad H_d=K_d+V_d.\label{eq:10}
\end{equation}
The $k_\ell$ convention matches \texttt{np.fft.fftfreq}; its Nyquist mode is assigned to the negative frequency branch. This is a \emph{periodic spectral} approximation to the continuum operator, not a hard-wall finite-difference stencil. A complete example should specify the box, grid, unit system and how boundary wrap-around is avoided \cite{ref26}.

\paragraph{Step 3: translate the potential into physical phase gates.} For a time interval $\tau$, $D_V(\tau)=\exp(-iV_d\tau/\hbar)$ is diagonal: every position basis state receives phase $e^{-iV(x_j)\tau/\hbar}$. To show precisely what a quantum gate means, take a \emph{four-site teaching example} ($n=2$), with a nonzero barrier only at $j=1\equiv|01\rangle$. Then
\begin{equation}
V_d=V_0|01\rangle\langle01|=\frac{V_0}{4}\left(I\otimes I-I\otimes Z+Z\otimes I-Z\otimes Z\right),\label{eq:11}
\end{equation}
\begin{equation}
D_V(\tau)=\operatorname{diag}(1,e^{-i\varphi},1,1),\qquad\varphi=V_0\tau/\hbar.\label{eq:12}
\end{equation}
In the logical ordering $|q_1q_0\rangle$, this unitary is \emph{exactly} the gate pattern $X(q_1)\allowbreak\,\mathrm{CP}(-\varphi;q_1,q_0)\allowbreak\,X(q_1)$, where CP adds a phase only to $|11\rangle$. The auxiliary $X$ gates select $|01\rangle$, so no physical barrier has been “replaced by” a CNOT; rather, a diagonal Hamiltonian projector is implemented by a controlled-phase operation. This four-site demonstration is an \emph{algebraic gate compilation exercise}, not a spatially resolved tunneling simulation. For a larger piecewise barrier, $V_d=V_0\sum_{j\in B}|j\rangle\langle j|$, and the phases can be compiled from multi-controlled phase operations, an explicit Pauli-$Z$ expansion, or an appropriate diagonal-unitary synthesis algorithm. Resource cost depends strongly on the structure of $B$ and is not assumed polynomial for arbitrary potentials \cite{ref37}.

\paragraph{Step 4: translate the kinetic operator.} In the Fourier basis the kinetic unitary is also diagonal:
\begin{equation}
D_K(\tau)=\operatorname{diag}\left(\exp\left[-i\frac{\hbar k_\ell^2}{2m}\tau\right]\right).\label{eq:13}
\end{equation}
For the same four-site example, $k=(2\pi/L)(0,1,-2,-1)$, so $D_K=\operatorname{diag}(1,e^{-i\alpha},e^{-4i\alpha},e^{-i\alpha})$, with $\alpha=\hbar\tau(2\pi/L)^2/(2m)$. The hardware-agnostic circuit block is therefore $F_-\to D_K\to F_-^\dagger$ in \emph{time order}. Standard textbook QFT circuits frequently use the opposite complex-exponential sign; to avoid a silent convention error, the correct forward/inverse orientation must be checked against Eq.~\eqref{eq:9}.

\paragraph{Step 5: compose evolution and read out physics.} For the second-order product formula, apply $D_V(\Delta t/2)$, $F_-$, $D_K(\Delta t)$, $F_-^\dagger$, and $D_V(\Delta t/2)$, and repeat $r$ times. In $d$ dimensions the registers tensorize and the kinetic energies add:
\begin{equation}
K_d=\sum_{\alpha=1}^d\left(I\otimes\cdots\otimes K_\alpha\otimes\cdots\otimes I\right),\quad V_d=\sum_{\mathbf j}V(\mathbf x_j)|\mathbf j\rangle\langle\mathbf j|.\label{eq:14}
\end{equation}
For a planar barrier, $V_d=V_x\otimes I_y$ in 2D or $V_x\otimes I_y\otimes I_z$ in 3D, simplifying the circuit. A projective measurement in the computational basis samples $|c_j(t)|^2$. The teacher then sums the measured or ideal probabilities over a \emph{specified} region on the transmitted side; outside a planar-scattering arrangement that region probability may also include bypass and diffraction and must not automatically be identified with pure tunneling.

\paragraph{What is actually executed here?} The numerical examples use an ideal statevector implementation in Python/NumPy: $D_V$ and $D_K$ are diagonal phases, while FFT/IFFT emulate the mathematical action of $F_-/F_-^\dagger$. A separate small-register verifier checks the Fourier block using elementary gates, and the accompanying added example checks the four-site controlled-phase mapping. \emph{The large 1D}–\emph{3D runs are not compiled gate-level Qiskit jobs and are not runs on real quantum processors}. The circuit representation is an instructional abstraction; a hardware implementation would require state preparation, gate synthesis, transpilation, repeated measurements, and noise analysis \cite{ref9,ref27}.

\begin{figure}[t]
\centering
\includegraphics[width=.98\linewidth]{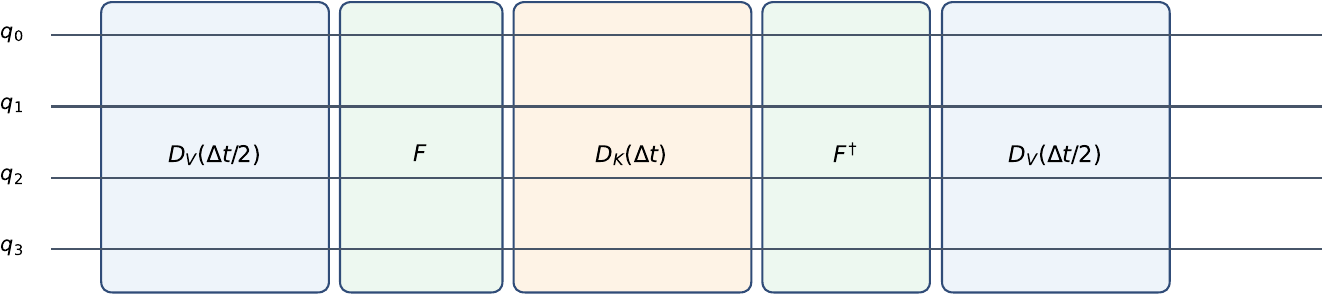}
\caption{Reusable ideal circuit block for one Strang time step. $F$ is a forward QFT on the position register(s), $D_K$ and $D_V$ are diagonal phase unitaries. The boxes suppress their elementary-gate decompositions: an arbitrary diagonal potential can require substantial synthesis cost. In the supplied multidimensional experiments the block is emulated exactly at the statevector level using FFTs; it was not executed on hardware.}\label{fig:2}
\end{figure}

\subsection{One symmetric split-operator step}

Let $\Delta t=t/r$ and define position and momentum phase operators
\begin{equation}
D_V(\tau)=\operatorname{diag}\left(e^{-iV_j\tau/\hbar}\right),\label{eq:15}
\end{equation}
\begin{equation}
D_K(\tau)=\operatorname{diag}\left(e^{-i\hbar|\mathbf{k}|^2\tau/(2m)}\right).\label{eq:16}
\end{equation}
A second-order symmetric splitting of $e^{-iH_dt/\hbar}$ (Strang splitting) is
\begin{equation}
U_{\Delta t}\simeq D_V(\Delta t/2)F^\dagger D_K(\Delta t)F D_V(\Delta t/2),\quad U(t)\simeq(U_{\Delta t})^r.\label{eq:17}
\end{equation}
In time order the circuit applies a half potential phase, forward QFT, full kinetic phase, inverse QFT, and a final half potential phase (Fig.~\ref{fig:2}). The leading \emph{local} splitting error is $O(\Delta t^3)$ for a fixed bounded finite-dimensional Hamiltonian, and the usual \emph{global} error is $O(t\Delta t^2)$; constants depend on commutators and the discretization \cite{ref38,ref26}.

The QFT has a known decomposition into Hadamard, controlled-phase, and swap gates. For an unrestricted  $n$-qubit diagonal unitary, however, a generic compilation requires exponentially many parameters/gates. Likewise, loading an arbitrary $2^n$-entry wave function can be expensive. A diagram containing only the five blocks in Fig.~\ref{fig:2} must \emph{not} be interpreted as a constant-depth implementable circuit. We treat it as a conceptual bridge between a known operator factorization and elementary quantum gates.

\subsection{Why transverse coordinates matter}

For a two-dimensional planar barrier $V(x,y)=V(x)$,
\begin{equation}
H_{2D}=H_x\otimes I_y+I_x\otimes\frac{\hat p_y^2}{2m};\qquad [H_x,\hat p_y^2]=0,\label{eq:18}
\end{equation}
and the time evolution factorizes. For a monochromatic plane wave at angle $\theta$ to the $x$ direction,
\begin{equation}
E_x=E\cos^2\theta,\qquad E_y=E\sin^2\theta,\qquad T_{2D}(E,\theta)=T_{\mathrm{pw}}(E_x).\label{eq:19}
\end{equation}
The last identity holds for an ideal translationally invariant planar barrier and fixed $k_x$. A finite packet again requires averaging over the incident $k_x$ distribution, not simply substituting its mean. This comparison gives students a reason to distinguish total kinetic energy from the energy \emph{normal} to a barrier.

For $V(x,y,z)=V(x)$, $H_{3D}=H_x+H_y+H_z$ in tensor-product notation, with commuting terms. An initially separable wave function remains separable and its $x$ marginal follows the matched 1D dynamics. This is a deliberate \emph{control example}, not evidence of newly discovered three-dimensional tunneling physics. It establishes a baseline from which a nonseparable potential can be studied.

\section{Computational examples and checks}

\subsection{Reproducible settings and numerical meaning}

All examples use dimensionless units $\hbar=m=1$, $V_0=3.5$, barrier thickness $a=1$, spatial interval $x\in[-32,32)$ and $\Delta t=0.03$, with 600 steps to $t=18$. The potential is $V_0$ on $-a/2\le x<a/2$ and zero outside. Gaussian packets start at $x_0=-16$, with $\sigma_x=3$. Normalization is imposed on the sampled state. The one- and two-dimensional horizontal grids have $N_x=256$; for the 2D example $N_y=128$ on $y\in[-32,32)$, and for the 3D example $N_y=N_z=32$ on $[-24,24)$.

The supplied code performs ideal Strang evolution with \texttt{numpy.fft}; these are classical statevector \emph{emulations of the QFT phase blocks}, not IBM/Qiskit hardware runs. To verify that the language of quantum gates is not merely decorative, an independent small-register verifier constructs the QFT from Hadamard, controlled-phase, and swap transformations for 2–5 qubits and compares it with the unitary discrete Fourier transform. Its observed maximum amplitude error was below $3\times10^{-16}$ (double precision). An additional gate-level QFT test constructs the complete split-step block in small 1D, 2D, and 3D registers, including nonseparable diagonal potentials, and agrees with FFT block evolution to better than $6\times10^{-16}$. The examples do \emph{not} include shot noise, finite quantum-processor coherence, error mitigation, or compiled diagonal-gate depths.

We report $P_R(t)=\sum_{x_j>2}|\Psi(x_j,t)|^2$ as a separated-packet right-side diagnostic. The threshold $x>2$ lies beyond the barrier and is kept fixed across dimensions. $P_R$ is not a transmission probability in configurations where the particle can go around a finite obstacle. All figures and the numerical data were generated by the accompanying Python scripts, with a fixed parameter set and no fitted constants.

\subsection{Module I: reconciling plane-wave and packet descriptions}

\begin{figure}[t]
\centering
\includegraphics[width=.95\linewidth]{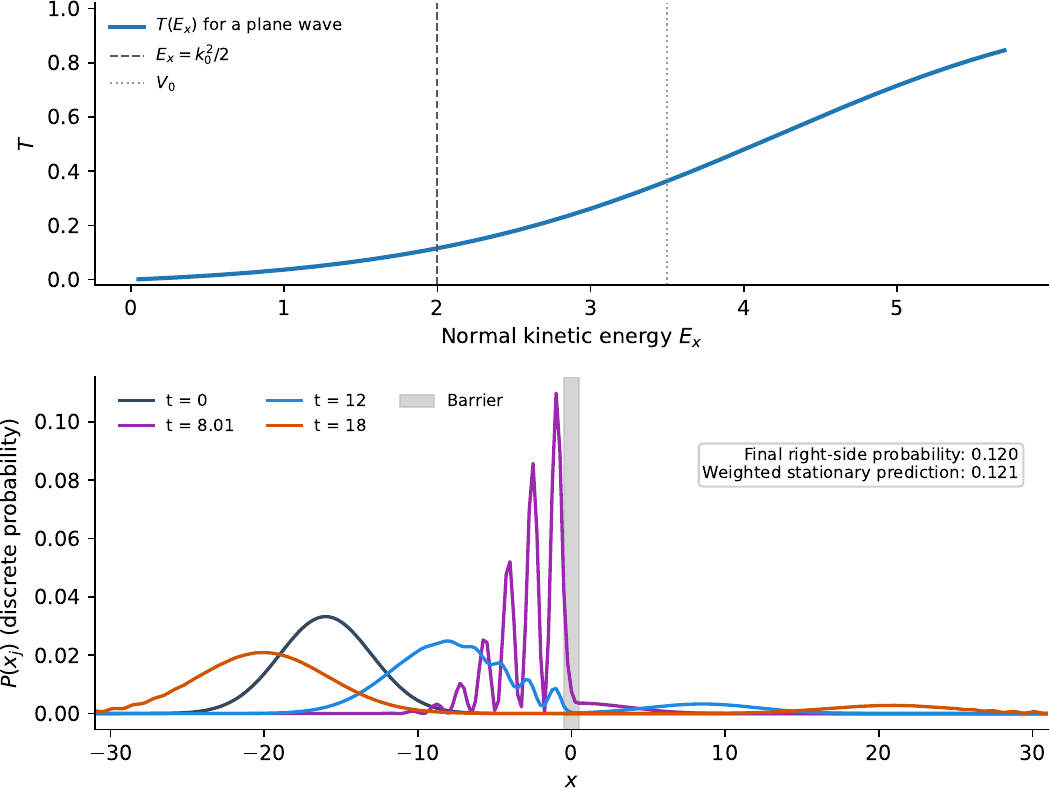}
\caption{One-dimensional analytical transmission $T(E_x)$ (top) and sampled packet probability over time (bottom). The shaded region marks the barrier. The spectrum-weighted stationary benchmark differs from the plane-wave prediction at the packet’s mean energy. The plotted values are generated by the supplied statevector code, not by measurements on students or quantum hardware.}\label{fig:3}
\end{figure}

For $k_0=2$, the central plane-wave energy is $E_0=2<V_0$. Equation~\eqref{eq:4} gives $T_{\mathrm{pw}}(E_0)=0.1156$. The incoming Gaussian has nonzero energy spread, so Eq.~\eqref{eq:6} gives the spectrum-weighted benchmark 0.1210, while the 256-point ideal split-step simulation gives $P_R(18)=0.1199$ (Table~\ref{tab:3}). In Fig.~\ref{fig:3}, the incident, interacting, and separated packets reveal how reflection and transmission are associated with spatial probability, and why one must wait until the packets separate before interpreting a region probability.

\subsection{Module II: oblique incidence in two dimensions}

\begin{figure}[t]
\centering
\includegraphics[width=1\linewidth]{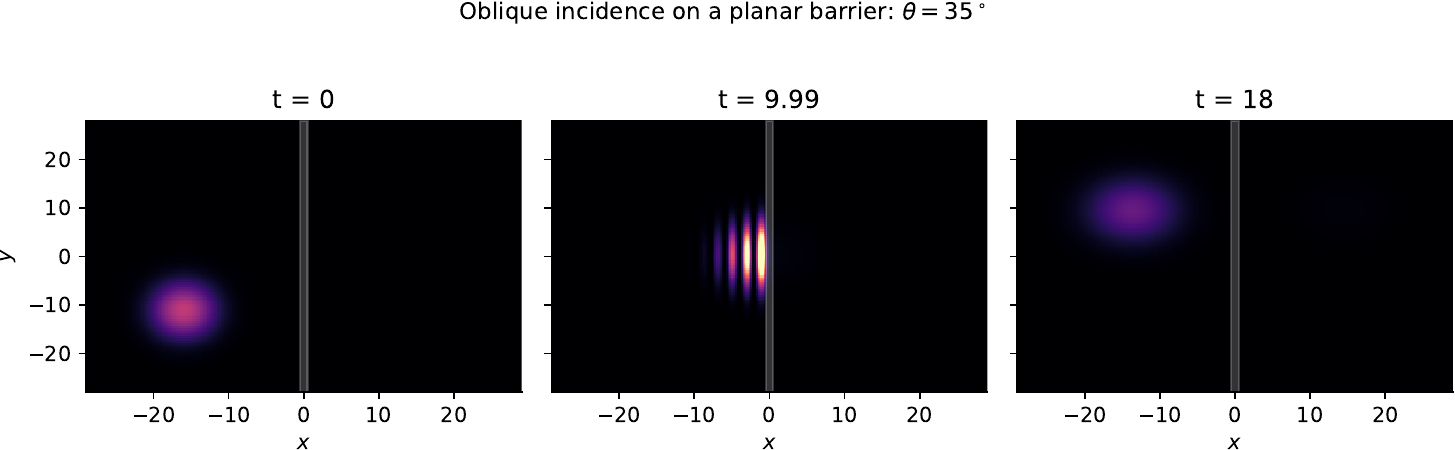}
\caption{Two-dimensional packet dynamics for a planar barrier at $35^\circ$ incidence. Brighter colors indicate higher probability at sampled grid points; the vertical shaded line is the barrier. The transverse drift is visible without any additional matching-condition calculation. This is a separable, translationally invariant potential, not an intrinsically nonseparable 2D barrier.}\label{fig:4}
\end{figure}

\begin{figure}[t]
\centering
\includegraphics[width=.82\linewidth]{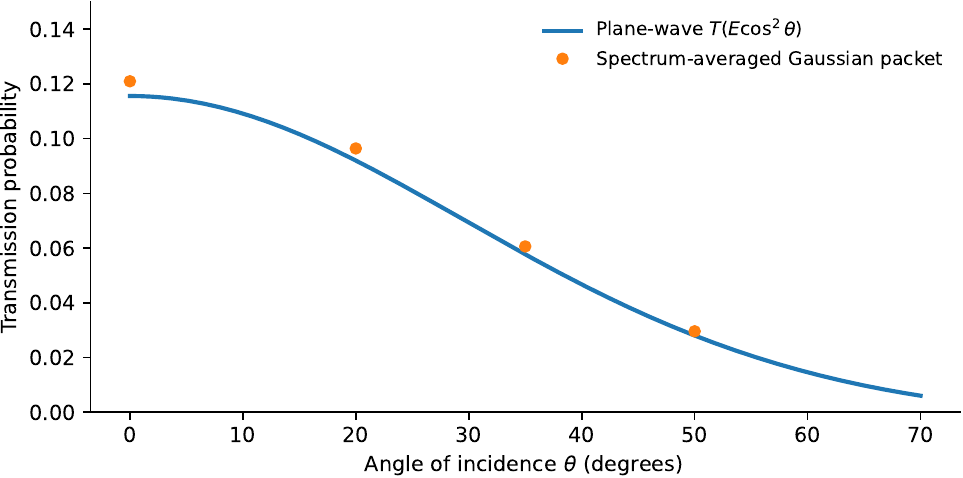}
\caption{Transmission as a function of oblique incidence. The curve uses $T_{\mathrm{pw}}(E\cos^2\theta)$ for $E=2$, while the circles average $T_{\mathrm{pw}}(k_x^2/2)$ over finite-width Gaussian incident spectra with the same $\sigma_x=3$. The circles are analytic-spectrum diagnostics, not separately run 2D simulations for every angle.}\label{fig:5}
\end{figure}

Take $\mathbf{k}_0=(2\cos35^\circ,2\sin35^\circ)$, with $y_0=-11$, $\sigma_y=4$. Although the central plane-wave kinetic energy remains $E_0=2$, the normal component drops to $E_x=1.3420$. Accordingly, the monochromatic prediction is $T_{\mathrm{pw}}(E_x)=0.0577$; incident-spectrum averaging gives 0.0606, and the simulated right-side value is $P_R(18)=0.0605$. Figure~\ref{fig:4} displays the spatiotemporal distribution. Figure~\ref{fig:5} shows how the stationary and finite-width packet predictions vary with the angle; the agreement should be understood only within the stated wave-packet and finite-grid assumptions.

\subsection{Module III: three-dimensional factorization as a test}

\begin{figure}[t]
\centering
\includegraphics[width=.84\linewidth]{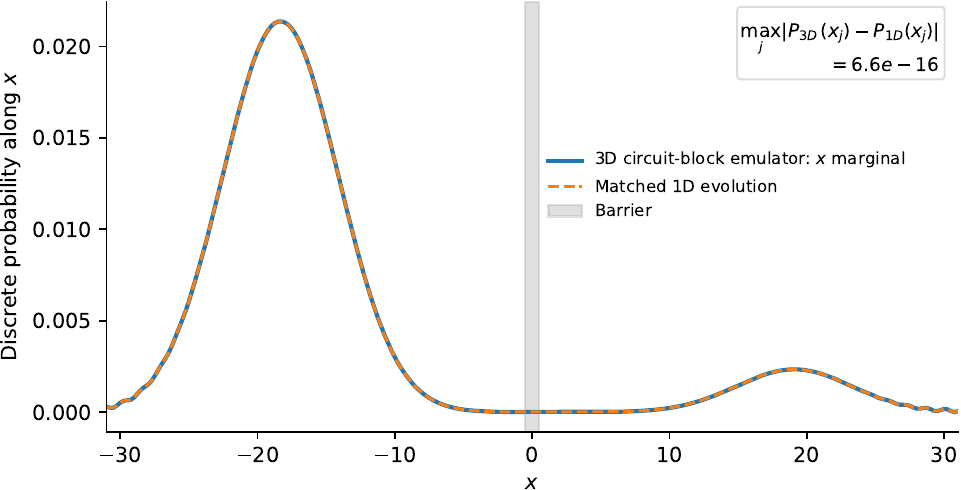}
\caption{$x$ marginal of an ideal three-dimensional wave-packet evolution compared with independently computed matched one-dimensional evolution. Their agreement to double precision is expected for $V(x,y,z)=V(x)$ and separable initial data.}\label{fig:6}
\end{figure}

For a planar barrier, an incident factorized Gaussian with $\mathbf{k}_0=(1.9,0.45,0.30)$ and widths (3, 3, 3) is evolved on a $256\times32\times32$ grid. The finite-time right-side probability is 0.0991. The independently evolved matched 1D problem has the same $x$ marginal up to a maximum absolute grid-point difference of $6.6\times10^{-16}$ (Fig.~\ref{fig:6}). This is the numerical manifestation of the factorization predicted by Eq.~\eqref{eq:18} and its 3D counterpart, and is well suited to a question about commuting tensor-product operators. It would be incorrect to present 3D as automatically a more difficult physical tunneling problem for this particular potential.

\subsection{Optional challenge: a finite obstacle is not a planar barrier}

\begin{figure}[t]
\centering
\includegraphics[width=1\linewidth]{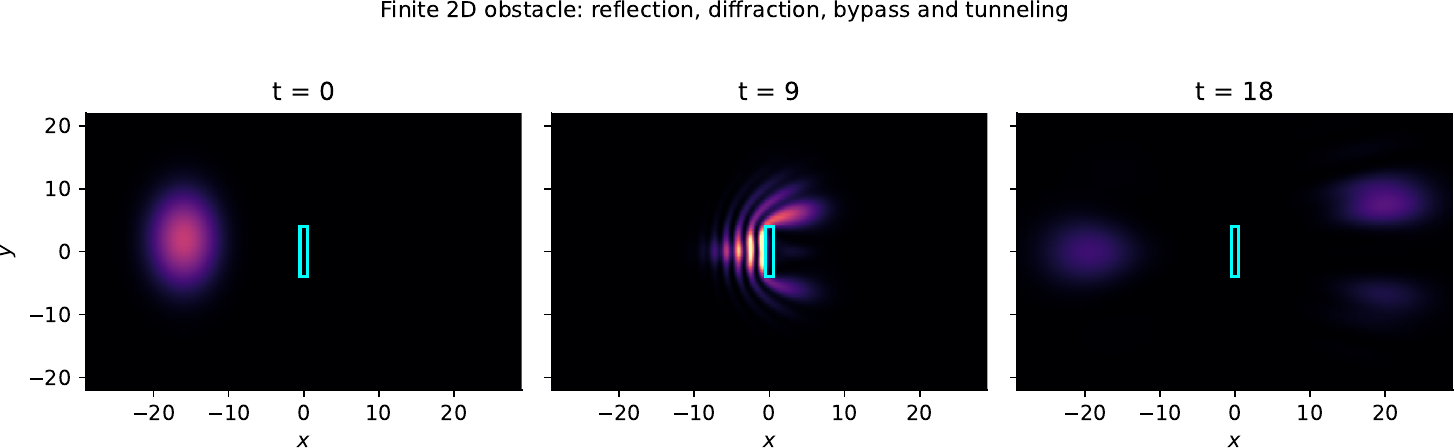}
\caption{Optional 2D challenge with a finite rectangular obstacle (cyan outline). This panel reveals motion around the obstruction, diffraction and interference as well as penetration. The right-region probability is a transmission-like diagnostic, not a pure tunneling probability.}\label{fig:7}
\end{figure}

A genuinely two-dimensional potential can be introduced as
\begin{equation}
V(x,y)=V_0\,\mathbf{1}_{[-a/2,a/2)}(x)\,\mathbf{1}_{(-b,b)}(y),\qquad b=4.\label{eq:20}
\end{equation}
With $k_x=2$, $k_y=0$, $y_0=2$, and $\sigma_y=5$, the simulated right-side probability at $t=18$ is 0.5798, much larger than for a barrier extending across the full $y$ direction. Figure~\ref{fig:7} shows why: amplitude can propagate around either end and diffract, as well as penetrate the potential region. There is no unique particle-trajectory decomposition of this coherent final state into a classical ‘bypass’ percentage and a ‘tunnel’ percentage. Students should therefore \emph{not} identify the full right-side probability with a tunneling coefficient.

\begin{table}[t]
\centering
\caption{Numerical demonstrations, not classroom results. $P_R$ uses $x>2$ at $t=18$. The spectral benchmark averages the standard stationary rectangular-barrier formula over the initial positive-$k_x$ distribution. All values are rounded.}\label{tab:3}
\small
\begin{tabular}{lrrr}\toprule
Case & Position qubits & $P_R(18)$ & Spectral $T$\\\midrule
1D, $k_x=2$ & 8 & 0.1199 & 0.1210\\
2D, $\theta=35^\circ$ & 15 & 0.0605 & 0.0606\\
3D, $k_x=1.9$ & 18 & 0.0991 & 0.1003\\
2D finite obstacle & 15 & 0.5798 & ---\\\bottomrule
\end{tabular}
\end{table}

\subsection{Grid and time-step checks}

Because the barrier contains sharp discontinuities, neither Fourier truncation nor split-operator error can be ignored. At fixed $\Delta t=0.03$, increasing the 1D grid from $N_x=128$ to 1024 changes $P_R(18)$ from 0.1128 to 0.1235. At $N_x=512$, reducing $\Delta t$ from 0.03 to 0.015 and 0.0075 yields 0.1230, 0.1217, and 0.1219 respectively. These values show that spatial and temporal convergence must be studied jointly; they are \emph{not} evidence of monotone convergence or exact agreement with the continuum benchmark. The final-time region also introduces a finite-time separation error.

\begin{figure}[t]
\centering
\includegraphics[width=.84\linewidth]{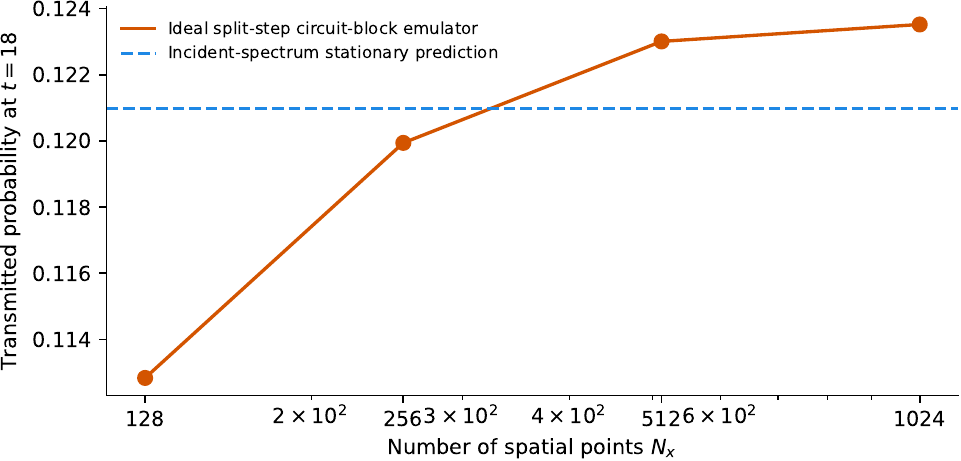}
\caption{Grid-refinement diagnostic for 1D at fixed $\Delta t=0.03$. The nonmonotone relation to the continuum spectrum-weighted benchmark warns against interpreting a single coarse grid as an exact scattering solution. Time-step refinement is reported in the text.}\label{fig:8}
\end{figure}

\section{Teaching sequence and assessment design}

The circuits are provided by the instructor; learners need not first master quantum-algorithm design. In an optional later track, advanced students may build the QFT block or compile simple phase gates. The learning sequence is intended to \emph{complement}, not replace, the analytic derivation. Here the integration is intentional: each stage translates among at least two disciplinary representations and concludes with an explanation of what the result means for the underlying physics or for an explicitly qualified professional context.

\subsection{Operational protocol for the instructor and learners}\label{sec:protocol}

The instructor treats the framework as a proposal for \emph{integrated education}: each activity has a physical claim, an associated mathematical or computational representation, and an explanation connected to a specified learner pathway. Instructors can adapt which professional context is discussed without changing the underlying one-particle Hamiltonian or claiming that the activity reproduces a real device.

\textbf{Instructor preparation (not learner activity).} Download the reproducibility package and check that the 1D stationary formula, the circuit-block emulator, the small-register gate tests, and all expected plots run in the available Python environment. Fix physical units ($\hbar=m=1$ in the supplied calculations), a consistent momentum convention, and a documented left/right measurement region. Precompute the 3D reference result when students have only laptop-level hardware; the 3D lesson can use a supplied dataset rather than imposing a long run on every device. Provide a worksheet with three columns: \emph{prediction, observed output}, and \emph{physical interpretation}.

\textbf{Before the lesson.} Each learner completes the short Python entry check in Sec.~\ref{sec:python} and reviews the previously taught 1D interface-matching argument. Failure on the Python diagnostic triggers scaffolding, not exclusion. A learner who only executes a prepared notebook is not presumed to understand a circuit; that understanding must be assessed separately by the mapping activity.

\textbf{Stage I: establish the reference.} Ask each student to predict whether $T_{\mathrm{pw}}(E)$ increases with barrier width and to distinguish flux transmission from spatial probability at a finite time. Following a 1D analytic derivation, learners overlay the stationary prediction and the Gaussian spectral average. The instructor highlights where finite packet width changes the comparison.

\textbf{Stage II: make the circuit visible.} Show Eq.~\eqref{eq:11} beside the controlled-phase demonstration: students identify the one computational basis state that acquires phase and calculate $D_V|01\rangle$. They then trace an operator-order diagram from $\hat p^2/(2m)+V(\hat x)$ to $H_d$, to $F_-$ and phase blocks, to $U_{\Delta t}$. The question is \emph{why} this is a simulation of the given Hamiltonian, not how to memorize a Qiskit command.

\begin{table}[t]
\centering
\caption{Proposed profession-oriented, interdisciplinary teaching–learning sequence for integrated education. Disciplinary connections and expected outputs are design proposals; duration, feasibility, and educational effectiveness are reserved for future classroom studies.}\label{tab:4}
\small
\renewcommand{\arraystretch}{1.1}
\begin{tabular}{@{}p{0.20\linewidth}p{0.46\linewidth}p{0.24\linewidth}@{}}\toprule
Stage & Proposed teaching–learning activity & Expected student output\\\midrule
Preparation: Python prerequisite & Connect Python/NumPy arrays and complex amplitudes to normalized quantum probability and 2D visualization. Check readiness for circuit tasks. & Completed Python entry check and a normalized probability plot.\\[3pt]
I: analytic 1D anchor & Link the Schrödinger equation and boundary conditions (physics/mathematics). Predict effects of $E$, $V_0$, and $a$; distinguish stationary and packet transmission. & Derived or interpreted $T_{\mathrm{pw}}(E)$ and explained the packet–plane-wave distinction.\\[3pt]
II: Hamiltonian-to-circuit mapping & Translate $\hat H=\hat K+\hat V$ (physics) into a finite matrix and QFT/phase-gate circuit (linear algebra/quantum information); verify a two-qubit case. & Annotated circuit and matrix-to-gate verification.\\[3pt]
III: 2D oblique incidence & Use the circuit notebook (computation) to vary $\theta$; connect transverse momentum conservation (physics) with $T_{\mathrm{pw}}(E\cos^2\theta)$ (mathematics). & Plot and physical explanation based on normal kinetic energy.\\[3pt]
IV: 3D extension & Use tensor-product structure (mathematics/quantum information) to predict and check the $x$ marginal in a separable 3D evolution (computation). & Prediction and explanation of 1D–3D marginal agreement.\\[3pt]
Optional: finite 2D obstacle & Compare a finite obstacle with an ideal planar barrier; use model critique to discuss diffraction, interference, and bypass before translating an insight to a professional setting. & Distinguish tunneling from bypass and specify one limit of a selected device analogy.\\[3pt]
\bottomrule
\end{tabular}
\end{table}

\textbf{Stage III: introduce one new dimension at a time.} First hold $|\mathbf{k}_0|$ fixed and vary the angle of incidence for a planar barrier; compare the 2D packet image with $T_{\mathrm{pw}}(E\cos^2\theta)$. Ask students to explain the conserved transverse momentum. Then reveal the 3D tensor-product Hamiltonian: students predict the 1D–3D equality of the $x$ marginal for factorized initial data and a potential $V(x)$, before viewing the already verified numerical result.

\textbf{Stage IV: transfer and critique.} In the optional finite-obstacle experiment, ask students to classify features as penetration, diffraction, interference, or propagation around the ends. Learners must state why a right-side probability alone does not isolate tunneling. Conclude with a profession-oriented transfer question linked to one of the contexts in Table~\ref{tab:1}. Require each learner to identify (i) a transferable physical principle, (ii) its mathematical or numerical representation, and (iii) a device-or material-specific limitation that prevents direct prediction from the ideal barrier.

\subsection{Feasibility and future pedagogical evaluation}

The primary design objective is coherent integration of disciplinary concepts and profession-related interpretation, not a demonstrated saving in instruction time. Reusing the 1D analytic result permits attention to be directed toward mathematical/circuit translation, numerical verification, and model critique. In a future evaluation, all time should be counted: Python preparation, explanation of circuit notation, notebook execution, troubleshooting, and assessment. Outcome measures should separately assess quantum-physics understanding, interdisciplinary representation/transfer, and elapsed total work time, compared with a well-designed classical numerical-simulation path, not only with an extended analytic course. A classical split-operator FFT notebook may be the simpler choice for some students and is a scientifically valid comparator.

A defensible future evaluation would use pre/post tasks on $T(E)$ versus packets, oblique incidence, separability, and finite-obstacle limitations, together with an explicit cross-disciplinary transfer task (for example, translating a tunneling principle to a semiconductor context while naming the omitted band-structure physics). It would report Python readiness, instructional and independent-work time, qualitative misconceptions, and performance on each criterion separately; a completed code plot or favorable learner opinion alone is not proof of integrated understanding. The present paper reports none of those empirical measurements.

\subsection{Targeted diagnostic prompts}

We recommend a predict–run–explain structure at each stage. A student first records an expectation, inspects a fixed-parameter circuit-block emulation, and then writes a physical explanation. Five sample prompts are:

\begin{list}{}{\setlength{\labelwidth}{0pt}\setlength{\itemindent}{-\leftmargin}\let\makelabel\descriptionlabel\setlength{\topsep}{4pt}\setlength{\itemsep}{4pt}}
\item[Q1.] At fixed $E$, if the incident packet is made narrower in $x$, must its transmission approach $T_{\mathrm{pw}}(E)$? Justify the answer using spectral width.

\item[Q2.] For a planar barrier, two packets have the same total kinetic energy but different incidence angles. Which one has larger transmitted probability, and why is total energy alone insufficient?

\item[Q3.] If a 3D packet is a tensor product and the potential depends only on $x$, what should the $x$-marginal probability distribution do? Which change to the potential invalidates the reasoning?

\item[Q4.] If a 2D packet appears to the right of a finite obstacle, can the entire probability be called tunneling? Identify at least two dynamical mechanisms present.

\item[Q5.] Select one professional context from Table~\ref{tab:1}. State one quantum-mechanical concept that transfers from the ideal barrier, identify the mathematical/circuit operation used to model it, and explain one assumption that prevents the notebook from predicting the real device.

\end{list}

For future work, an instructor-developed rubric could score three distinct dimensions—physical correctness, translation among mathematical/computational representations, and profession-context transfer with appropriate model limitations—at levels (0) unsupported, (1) partially justified, and (2) correctly justified. The same rubric could support future classroom research, but it has \emph{not} been validated as a research instrument, and no assessment scores are reported here. Correct answers and common pitfalls are provided in Appendix A.

\section{Scope, limitations, and ethical reporting}

Three distinctions are essential. First, \emph{a two- or three-dimensional wave function does not require a two- or three-qubit register}: the coordinate grid size determines qubit count. Second, \emph{a QFT-block emulator does not demonstrate a quantum speedup}: the computations here use classical FFTs with conventional statevector storage and are not NISQ-device experiments. Third, \emph{simulated probability to the right of an obstacle need not measure tunneling}: open paths, diffraction, and interference can contribute.

The pedagogical contribution is a proposed integrated-education lesson design that makes the connections between physics, mathematics, computation, quantum-circuit language, and professional contexts explicit and provides reproducible examples. We have not interviewed students, collected institutional assessment data, administered a validated questionnaire, or compared learning outcomes against a control group. Therefore, the paper makes no claims about reduced time-to-mastery, improved disciplinary or interdisciplinary understanding, professional competencies, career aspirations, increased achievement, or greater engagement. Python preparation is an explicit prerequisite rather than an invisible cost. No fixed lesson duration is prescribed here: instructional time, feasibility, and any learning-time advantage relative to analytic or classical numerical alternatives must be measured in subsequent classroom studies. Whether the lessons improve student reasoning is likewise an open empirical question.

Our simulation also has technical limitations: periodic numerical boundaries; finite spatial and momentum resolution; abrupt potential boundaries that demand convergence checks; finitely many time steps; a right-region diagnostic rather than an asymptotic scattering extraction; ideal state preparation and diagonal unitaries; and unmeasured hardware costs for decomposition and noisy execution. In particular, the ability to \emph{write} a potential phase matrix compactly does not imply efficient hardware compilation. The optional nonseparable example is qualitative and should not be used to infer a uniquely defined quantum tunneling pathway.

\section{Conclusion}

We have proposed a profession-oriented, interdisciplinary lesson design for integrated education that uses quantum tunneling as a shared problem connecting physics, mathematics, computational simulation, quantum circuits, and selected professional contexts. Its disciplinary anchor is the familiar one-dimensional rectangular-barrier calculation, which is extended to wave-packet evolution in one, two, and three spatial dimensions. The 1D example distinguishes stationary and packet transmission. The 2D planar-barrier example makes the normal kinetic energy visible through oblique incidence; the 3D example checks the consequences of separability. A finite obstacle then exposes a limitation of applying a one-dimensional tunneling intuition without considering geometry and open paths. The instructional sequence specifies intended student artifacts that connect physical predictions, mathematical operators, numerical checks, and qualified professional transfer, rather than treating cross-disciplinary examples as sufficient evidence of integration. Quantum circuits are a representational teaching aid, not a substitute for analytic physics. Whether this integrated design is practical, time-efficient, or educationally effective for university students remains unknown until classroom evaluation. A classroom evaluation and an independently tested gate-level implementation on realistic hardware remain future work.

\section*{Data and code availability}

A reproducibility package accompanies this draft, containing the main LaTeX source, figures, numerical results, the FFT-based ideal-circuit emulator, a small-register gate-level QFT verifier, and \emph{additional, small-grid} teaching examples written in Qiskit and PennyLane (Appendices D–G). The original figures can be regenerated using NumPy and Matplotlib, without a cloud quantum service. The optional SDK examples require local installations of their respective open-source packages; no hardware access is required. An archival repository URL, software versions, and framework-level reproducibility logs should be supplied before public submission.

\section*{Author contributions and competing interests}

The four author names and their common affiliation are listed as supplied. Individual contributions and the corresponding-author email require approval before submission. Funding and competing-interest statements are likewise pending author confirmation.

\clearpage
\appendix

\section{Instructor worksheet and worked physical interpretations}

\paragraph{Q1 (packet width).} Making $\sigma_x$ smaller broadens the momentum spectrum (for the specified Gaussian $\sigma_x\sigma_k=1/2$). The packet generally samples a broader range of $T_{\mathrm{pw}}(E_x)$, so there is no general requirement that its transmission approach the monochromatic value at the mean energy. In the broad-packet limit, with a suitably narrow positive-momentum spectrum, the approximation improves.

\paragraph{Q2 (2D incidence).} A planar barrier depends on $x$ only. The $y$ momentum is conserved, and the $x$ sector sees $E_x=E\cos^2\theta$. Oblique incidence at fixed $E$ reduces $E_x$ and typically suppresses transmission in the illustrated sub-barrier regime. State that this prediction assumes an effectively planar translationally invariant barrier.

\paragraph{Q3 (3D factorization).} If $|\Psi(0)\rangle=|\psi_x\rangle\otimes|\psi_y\rangle\otimes|\psi_z\rangle$ and $V=V(x)$, commuting Hamiltonian terms imply a tensor product of evolutions; the $x$ marginal equals that of the 1D $x$ evolution. A potential $V(x,y)$ coupling the coordinates generally invalidates the factorization.

\paragraph{Q4 (finite obstacle).} A wave packet can diffract and pass around either end of a finite-width 2D obstacle, in addition to penetrating the high-potential region. The total right-region probability does not uniquely separate these coherent contributions into exclusive classical paths; phase and interference matter.

\noindent\textbf{Follow-up calculation.} Derive Eq.~\eqref{eq:19} by using the separated ansatz $\Psi(x,y)=\phi(x)e^{ik_yy}$. Insert this into the time-independent two-dimensional Schrödinger equation and show that $\phi(x)$ obeys the one-dimensional equation with effective energy $E-\hbar^2k_y^2/(2m)$. Then explain when this separation ceases to be valid.

\section{Circuit and simulation consistency checks}

For each coordinate register $F_-$ is defined by
\begin{equation}
F_-|j\rangle=\frac1{\sqrt N}\sum_{k=0}^{N-1}e^{-2\pi ijk/N}|k\rangle.\label{eq:21}
\end{equation}
The verifier implements its inverse $F_+=F_-^\dagger$ with Hadamard, controlled-phase, and swap transformations, then uses complex conjugation to implement $F_-$. Checking every computational basis vector is possible for a small register; the released numerical test uses a seeded random state for 2–5 qubits. For a standard FFT convention, $F_-\Psi=\mathrm{FFT}(\Psi)/\sqrt N\quad\text{and}\quad F_-^\dagger\Psi=\sqrt N\,\mathrm{IFFT}(\Psi)$. Consequently, the scale factors cancel within Eq.~\eqref{eq:17}, allowing the efficient NumPy implementation. In multiple dimensions the Fourier transform is the tensor product $F=\bigotimes_\alpha F_{-,\alpha}$.

Normalization serves as a separate consistency test: each ideal substep is unitary, so the discrete sum of squared amplitudes must remain one up to floating-point error. In all supplied main examples the final norm differed from unity by less than $7\times10^{-14}$. Norm conservation is necessary but not sufficient for physical convergence, as Fig.~\ref{fig:8} demonstrates.

\clearpage
\section{Worked four-site gate example and reproducibility protocol}

For $N=4$, label the computational states in the order $|00\rangle$, $|01\rangle$, $|10\rangle$, $|11\rangle$. Let the potential take the value $V_0$ only at grid site $j=1$. The hand calculation is
\begin{equation}
V_d=\begin{pmatrix}0&0&0&0\\0&V_0&0&0\\0&0&0&0\\0&0&0&0\end{pmatrix},\quad e^{-iV_d\tau/\hbar}=\begin{pmatrix}1&0&0&0\\0&e^{-i\varphi}&0&0\\0&0&1&0\\0&0&0&1\end{pmatrix},\quad\varphi=V_0\tau/\hbar.\label{eq:22}
\end{equation}
The gate sequence $X(q_1),\mathrm{CP}(-\varphi;q_1,q_0),X(q_1)$ produces exactly this matrix. The corresponding Qiskit syntax is \texttt{qc.x(1); qc.cp(-phi, 1, 0); qc.x(1)} if the logical order is $|q_1q_0\rangle$. No global-phase adjustment is necessary for this projector-gate construction. The independent \texttt{code/hamiltonian\_to\_circuit\_demo.py} reproduces the two $4\times4$ matrices using NumPy and asserts agreement. The example is deliberately too coarse to resolve a physical barrier; its function is to teach how a term in a Hamiltonian becomes a conditional phase operation. IBM’s documented controlled-phase gate provides the corresponding circuit primitive \cite{ref37}.

For the kinetic part choose $L=4\Delta x$ and $\alpha=\hbar\tau(2\pi/L)^2/(2m)$. Define $F_-$ by Eq.~\eqref{eq:9}; then $U_K=F_-^\dagger\operatorname{diag}(1,e^{-i\alpha},e^{-4i\alpha},e^{-i\alpha})F_-$. The companion code verifies $U_K$ against direct matrix exponentiation of $K_d$ for the four-site example and the symmetric single-step evolution against a direct matrix product. It does not claim to implement a fault-tolerant or hardware-optimized synthesis of the arbitrary kinetic diagonal.

\paragraph{Compact student coding check (NumPy).}\mbox{}\par 

\begin{lstlisting}[basicstyle=\ttfamily\normalsize,frame=none,numbers=none]
import numpy as np
phi = 0.7
V = np.diag([0., 1., 0., 0.])
DV_from_H = np.diag(np.exp(-1j * phi * np.diag(V)))
DV_from_gate = np.diag([1., np.exp(-1j*phi), 1., 1.])
assert np.allclose(DV_from_H, DV_from_gate)
\end{lstlisting}

This compact check tests a mathematically exact fact. In the main numerical examples, separate physical checks are required for probability normalization, finite-box effects, spatial resolution, time-step convergence, and the validity of the observable definition. An $n$-qubit statevector carries $2^n$ complex amplitudes, whereas compiling a generic diagonal phase operation or preparing arbitrary initial amplitudes can be costly. Such costs must not be hidden by calling a NumPy diagonal array a cheap hardware gate.

\section{Shared Python model for the Qiskit and PennyLane worksheets}

The following three files form one reproducible teaching exercise: the shared \texttt{teaching\_model.py} fixes the physical and numerical conventions; \texttt{teaching\_qiskit.py} and \texttt{teaching\_pennylane.py} implement the same symmetric split step using their respective circuit APIs. The example uses a rectangular \emph{planar} barrier, $V(x)=V_0$ for $|x|<a/2$ and zero otherwise, and the same separable Gaussian initial state in one, two, and three spatial dimensions. Units are $\hbar=m=1$. Coordinates are encoded on periodic computational grids with $N_x=16$, $N_y=8$, and $N_z=4$ sites (4, 7, and 9 total qubits respectively). These coarse resolutions and the shorter propagation time are intentionally chosen for notebook exercises. They are \emph{not} converged simulations of continuum tunneling and are not intended to reproduce the numerical values in Table~\ref{tab:3}.

The Hamiltonian-to-circuit correspondence is explicit. The array potential supplies $V_d=\operatorname{diag}(V_j)$, hence \texttt{phase\_v} encodes $\exp(-iV_d\Delta t/2)$. For each Cartesian axis, \texttt{phases\_k} encodes $\exp[-ik_\alpha^2\Delta t/2]$ in its Fourier basis. Each step therefore applies $D_V(\Delta t/2)$, then $F_{-,\alpha}^\dagger D_{K,\alpha}F_{-,\alpha}$ for every coordinate, followed by the second $D_V(\Delta t/2)$. An independent FFT-based statevector evolution is computed from precisely the same data. All three dimensions use a \emph{factorizable} barrier, so equality of the $x$ marginal is expected and must not be interpreted as a general 3D simulation speedup.

\noindent\textbf{Installation and sequence.} Install NumPy, Qiskit and PennyLane; keep the three source files in a directory named code/. From the project root, run:

\begin{lstlisting}[basicstyle=\ttfamily\normalsize,frame=none,numbers=none,language={}]
python code/teaching_model.py
python code/teaching_qiskit.py
python code/teaching_pennylane.py
\end{lstlisting}

The first command requires NumPy only; it validates normalization, the periodic Fourier convention, and agreement of the separable $x$ marginals. The framework scripts calculate ideal statevectors and compare \emph{complex amplitudes}, rather than just probabilities, against this reference. The two frameworks differ in their wire-order conventions: the code explicitly places the $x$ register in the most-significant logical position in both cases.

\begin{lstlisting}[caption={\texttt{teaching\_model.py}: shared physical problem, periodic spectral discretization, and reference test.},label={lst:1}]
"""Shared teaching model for Qiskit and PennyLane appendices.

Ideal periodic spectral grid; hbar=m=1.  A planar rectangular barrier V(x)
is used in d=1,2,3 to test tensor-product separation.  This is a small
illustrative grid, NOT a converged continuum scattering calculation.
"""
import numpy as np

DT = 0.35
STEPS = 12
V0 = 2.2
WIDTH = 2.0


def setup(dim):
    """Return the same grid, Hamiltonian phases, and state for both tools."""
    if dim not in (1, 2, 3):
        raise ValueError('dim must be 1, 2, or 3')
    sizes = (16, 8, 4)[:dim]  # 4, 7, or 9 position qubits
    lengths = (16.0, 16.0, 16.0)[:dim]
    centers = (-4.5, -2.0, 0.0)[:dim]
    widths = (1.6, 2.5, 3.0)[:dim]
    momenta = (1.5, 0.45, 0.20)[:dim]
    xs, phases_k, factors = [], [], []
    for n, length, center, width, momentum in zip(
            sizes, lengths, centers, widths, momenta):
        x = (np.arange(n) - n // 2) * length / n
        k = 2.0 * np.pi * np.fft.fftfreq(n, d=length / n)
        a = np.exp(-(x - center)**2 / (4.0 * width**2)
                   + 1j * momentum * x)
        a /= np.linalg.norm(a)
        xs.append(x)
        phases_k.append(np.exp(-0.5j * DT * k**2))
        factors.append(a)
    initial = factors[0]
    for factor in factors[1:]:
        initial = np.kron(initial, factor)  # x slowest; z fastest
    vx = V0 * (np.abs(xs[0]) < WIDTH / 2)
    shape = tuple(sizes)
    potential = np.broadcast_to(vx.reshape((-1,) + (1,) * (dim-1)),
                                shape).ravel()
    return dict(dim=dim, sizes=shape, qubits=tuple(n.bit_length()-1 for n in sizes),
                xs=xs, initial=initial, potential=potential,
                phase_v=np.exp(-0.5j * DT * potential),
                phases_k=phases_k)


def fft_reference(case):
    """Reference Strang step with exact discrete FFTs, no quantum SDK."""
    shape = case['sizes']
    psi = case['initial'].reshape(shape).copy()
    half_v = case['phase_v'].reshape(shape)
    for _ in range(STEPS):
        psi *= half_v
        for axis, kinetic_phase in enumerate(case['phases_k']):
            reshape = [1] * case['dim']
            reshape[axis] = len(kinetic_phase)
            psi = np.fft.fft(psi, axis=axis, norm='ortho')
            psi *= kinetic_phase.reshape(reshape)
            psi = np.fft.ifft(psi, axis=axis, norm='ortho')
        psi *= half_v
    return psi.ravel()


def report(label, case, state, reference):
    """Normalize, compare amplitudes, and compute a finite-time diagnostic."""
    max_err = float(np.max(np.abs(state - reference)))
    norm = float(np.vdot(state, state).real)
    prob_x = np.abs(state.reshape(case['sizes']))**2
    if case['dim'] > 1:
        prob_x = np.sum(prob_x, axis=tuple(range(1, case['dim'])))
    p_right = float(np.sum(prob_x[case['xs'][0] > 2.0]))
    print(f'{label}: d={case["dim"]}, qubits={sum(case["qubits"])}, '
          f'norm={norm:.10f}, max amplitude error={max_err:.2e}, '
          f'P(x>2,t={STEPS*DT:g})={p_right:.6f}')
    assert abs(norm - 1.0) < 1e-9
    assert max_err < 1e-9
    return prob_x


if __name__ == '__main__':
    # Runs without Qiskit or PennyLane; an independent numerical baseline.
    marginals = []
    for dimension in (1, 2, 3):
        case = setup(dimension)
        result = fft_reference(case)
        marginals.append(report('NumPy reference', case, result, result))
    assert np.max(np.abs(marginals[0] - marginals[1])) < 1e-10
    assert np.max(np.abs(marginals[0] - marginals[2])) < 1e-10
    print('PASS: separable planar barrier has identical x marginals.')
\end{lstlisting}

\section{Qiskit worksheet: constructing the split-step circuit}

The Qiskit implementation uses \texttt{QuantumCircuit}, \texttt{DiagonalGate}, \texttt{QFTGate}, and \texttt{Statevector}, as documented in the IBM Quantum SDK API \cite{ref39}. A \texttt{QFTGate} acts with the positive-exponent convention, so its inverse applies the negative-exponent transform required by our FFT convention; the forward \texttt{QFTGate} then restores the position basis. The full-barrier phase and each per-axis kinetic phase are encoded as ideal diagonal-gate instructions. Students should identify these as \emph{logical} gates: arbitrary state preparation and generic diagonal gates may require costly decompositions on hardware. This example does not use shots, noise, transpilation, or a quantum processor.

\begin{lstlisting}[caption={\texttt{teaching\_qiskit.py}: ideal 1D–3D circuit implementation using Qiskit.},label={lst:2}]
"""Qiskit 2.x: phase gates + inverse QFT + kinetic gates + QFT.
Run: python code/teaching_qiskit.py   (from project root)
"""
import numpy as np
from qiskit import QuantumCircuit
from qiskit.circuit.library import DiagonalGate, QFTGate
from qiskit.quantum_info import Statevector
from teaching_model import STEPS, fft_reference, report, setup


def evolve(case):
    total = sum(case['qubits'])
    qc = QuantumCircuit(total)
    # Qiskit uses little-endian bit significance. The x register is
    # assigned the most-significant bits; y/z use lower-significance bits.
    groups, first = [], total
    for bits in case['qubits']:
        first -= bits
        groups.append(list(range(first, first + bits)))
    all_wires = list(range(total))
    qc.initialize(case['initial'], all_wires)
    # In each axis: QFTGate inverse is the negative-exponent DFT (NumPy fft).
    # The adjoint QFTGate converts back to the position basis.
    for _ in range(STEPS):
        qc.append(DiagonalGate(case['phase_v']), all_wires)
        for wires, kinetic in zip(groups, case['phases_k']):
            qc.append(QFTGate(len(wires)).inverse(), wires)
            qc.append(DiagonalGate(kinetic), wires)
            qc.append(QFTGate(len(wires)), wires)
        qc.append(DiagonalGate(case['phase_v']), all_wires)
    # The circuit is a teaching-level ideal simulator, not a hardware-ready
    # circuit: arbitrary state preparation and generic diagonal gates are costly.
    return qc, Statevector.from_instruction(qc).data


if __name__ == '__main__':
    marginals = []
    for dimension in (1, 2, 3):
        case = setup(dimension)
        circuit, psi = evolve(case)
        marginals.append(report('Qiskit', case, psi, fft_reference(case)))
        if dimension == 1:
            print('One-dimensional teaching circuit (first lines):')
            print(str(circuit.draw(output='text', fold=95))[:1200])
    # With a planar V(x), transverse dynamics factorizes exactly.
    assert np.max(np.abs(marginals[0] - marginals[2])) < 1e-9
\end{lstlisting}

\section{PennyLane worksheet: the same Hamiltonian on different wires}

In PennyLane the same method uses \texttt{qml.StatePrep}, \texttt{qml.DiagonalQubitUnitary}, \texttt{qml.QFT}, and \texttt{qml.adjoint(qml.QFT)} on a local \texttt{default.qubit} simulator. The QFT and diagonal operators are described in the PennyLane reference API \cite{ref40}. Because the shared input and the NumPy reference are identical, students can compare amplitude-level outputs of two independently specified circuit frameworks. A small $\ell^\infty$ difference tests an implementation, not physical convergence to the continuum solution.

\begin{lstlisting}[caption={\texttt{teaching\_pennylane.py}: corresponding 1D–3D ideal circuit implementation.},label={lst:3}]
"""PennyLane 0.4x: ideal QFT and diagonal-phase circuit simulator.
Run: python code/teaching_pennylane.py   (from project root)
"""
import numpy as np
import pennylane as qml
from teaching_model import STEPS, fft_reference, report, setup


def evolve(case):
    total = sum(case['qubits'])
    wires_all = list(range(total))
    # PennyLane wire 0 is the most-significant bit of qml.state().
    groups, offset = [], 0
    for bits in case['qubits']:
        groups.append(list(range(offset, offset + bits)))
        offset += bits
    dev = qml.device('default.qubit', wires=wires_all, shots=None)

    @qml.qnode(dev)
    def circuit():
        qml.StatePrep(case['initial'], wires=wires_all)
        for _ in range(STEPS):
            qml.DiagonalQubitUnitary(case['phase_v'], wires=wires_all)
            for wires, kinetic in zip(groups, case['phases_k']):
                qml.adjoint(qml.QFT)(wires=wires)  # negative-exponent DFT
                qml.DiagonalQubitUnitary(kinetic, wires=wires)
                qml.QFT(wires=wires)
            qml.DiagonalQubitUnitary(case['phase_v'], wires=wires_all)
        return qml.state()

    return circuit, np.asarray(circuit(), dtype=np.complex128)


if __name__ == '__main__':
    marginals = []
    for dimension in (1, 2, 3):
        case = setup(dimension)
        circuit, psi = evolve(case)
        marginals.append(report('PennyLane', case, psi, fft_reference(case)))
        if dimension == 1:
            print('PennyLane circuit excerpt:')
            print(qml.draw(circuit, max_length=95)()[:1000])
    assert np.max(np.abs(marginals[0] - marginals[2])) < 1e-9
\end{lstlisting}

\section{Suggested student tasks and software-validation boundary}

\begin{enumerate}

\item Before running code: derive $D_V(\Delta t/2)$ and $D_K(\Delta t)$ from the discretized Hamiltonian, and explain why the QFT and its adjoint bracket the kinetic gate.

\item One dimension: change $V_0$ or $a$ in the shared script; predict the effect on $P_R(t)$ before running both circuit implementations. Distinguish this finite-time region probability from the asymptotic $T(E)$.

\item Two dimensions: vary the transverse momentum while holding $k_x$ fixed, then hold the \emph{total} momentum fixed and vary the incidence angle. Explain why only the normal component controls transmission through an infinite planar barrier.

\item Three dimensions: check the $x$ marginals in the separable planar case. Explain why adding a $y$-dependent obstacle would invalidate this simple tensor factorization and change the physical interpretation of right-region probability.

\item Interpretation: report the state norm, the largest complex amplitude error against the NumPy reference, and the computational-grid size. Contrast these algebraic consistency tests with the spatial and time-step convergence study in the main text.

\end{enumerate}

These examples use ideal matrix-level gate instructions on small grids. The reference NumPy script and Fourier-matrix checks can be verified without either framework. The source distribution provides the SDK scripts for local execution, but no assertion of a completed framework-specific runtime test, hardware demonstration, or classroom intervention is made here.

\end{document}